\documentclass[10pt,conference]{IEEEtran}
\IEEEoverridecommandlockouts
\usepackage{graphicx}
\usepackage{url}
\usepackage{amsmath}
\usepackage{color}
\usepackage{amssymb}
\usepackage{booktabs}
\def\BibTeX{{\rm B\kern-.05em{\sc i\kern-.025em b}\kern-.08em
    T\kern-.1667em\lower.7ex\hbox{E}\kern-.125emX}}

\title{Learning to Orchestrate ISAC Robots for Spatial Digital-Twin Freshness in Smart Factories}

\author{
\IEEEauthorblockN{Elif Ebru Ohri\IEEEauthorrefmark{1},
                  Francesca Fossati\IEEEauthorrefmark{1},
                  Anastasios Giovanidis\IEEEauthorrefmark{1},\\
                  Dianne Scherly Varela de Medeiros\IEEEauthorrefmark{2},
                  Diogo Menezes Ferrazani Mattos\IEEEauthorrefmark{2}}
\IEEEauthorblockA{\IEEEauthorrefmark{1}Sorbonne University, LIP6, Paris, France\\
                  \{Elif-Ebru.Ohri, Francesca.Fossati, Anastasios.Giovanidis\}@lip6.fr\\
                  \IEEEauthorrefmark{2}Universidade Federal Fluminense (UFF), Niter\'{o}i, Brazil\\
                  \{DianneScherly, diogo\_mattos\}@id.uff.br}
}

\begin{document}
\maketitle

\begin{abstract}
Digital twins (DTs) can provide autonomous mobile robots with a shared view of a smart factory beyond their local sensing range, but maintaining a fresh spatial representation competes with robot services for limited communication and computing resources. We propose MetaLore-ISAC, a learning-based orchestration framework in which ISAC-capable robots complement sparse static sensors by opportunistically sensing and refreshing the zones they traverse. We introduce the Age of Zone Information (AoZI) to track spatial DT freshness, including coverage gaps unobserved by static sensors. A deep reinforcement learning agent at the edge jointly adapts communication and computation resource allocation and two sensing thresholds, while each robot locally decides whether to sense or communicate based on the freshness of its current zone and its transmission backlog. This threshold-based control keeps the action space independent of the number of robots while adapting sensing to spatial staleness and congestion. Simulations show that, below capacity, MetaLore-ISAC maintains comparable freshness while serving 48\% more requests than the best fixed policy; near capacity, it reduces service delay by 7.7× and served-data staleness by 3.6×, while approximately doubling throughput.
\end{abstract}


\section{Introduction}

With the commercial rollout of fifth-generation (5G) networks and the research effort now turning toward sixth-generation (6G) systems, wireless connectivity has become a foundation of the modern smart factory~\cite{saad2019vision6gwirelesssystems}. Industry~4.0 production increasingly relies on fleets of Autonomous Mobile Robots (AMRs) that transport material, inspect equipment, and cooperate on assembly tasks across a shared shop floor~\cite{FRAGAPANE2021405}. Safe and coordinated operation of these robots depends on a precise and up-to-date view of the production environment. The view of a single robot, however, is limited: its onboard sensors can be blocked by machinery, storage racks, human operators, or other robots, and cannot see beyond their line of sight. Yet reliable perception of the shared workspace is critical for tasks such as collision avoidance and motion planning.

To address this, the factory maintains a digital twin (DT) of the shop floor, a continuously updated virtual representation of the production environment, including the positions of robots, workpieces, operators, and obstacles, built from sensor observations. Robots query this twin to obtain a more complete view of their surroundings than their own sensors provide. The twin is hosted at a base station (BS) with edge-computing capability to which robots upload observations and from which they retrieve twin-based information.

Since the twin supports safety-critical decisions, its value depends on its freshness: a twin that lags behind the physical environment can lead robots to act on outdated information. Keeping the twin fresh, however, has a cost, as the environment must be observed continuously, and these observations compete for the same limited communication and computing resources that serve the robots' requests. Keeping the twin fresh and serving requests in time are therefore conflicting goals, which makes maintaining a networked DT a resource-allocation problem: how should communication and computation resources be allocated to balance synchronization freshness against service delay?

Our prior work, MetaLore~\cite{ohri2025metalorelearningorchestratecommunication}, addressed this question with a deep reinforcement learning (DRL) agent that dynamically splits communication bandwidth and computing capacity between static sensors and user devices in a Metaverse environment. MetaLore, however, rests on two limiting assumptions. First, device roles are fixed: the environment is observed only by static sensors, while users only retrieve information from the twin. Second, MetaLore does not explicitly model the spatial freshness of the twin: each request draws its twin information from the closest sensor, so freshness is defined relative to that sensor 
rather than to the location of the request, and regions that no static sensor covers are not represented. MetaLore can therefore manage the freshness--delay trade-off, but it cannot capture how fresh the twin is across the whole environment, including its uncovered regions.

To overcome these limitations, we propose MetaLore-ISAC, an extension of MetaLore that jointly orchestrates communication, computation, and robot sensing for DT synchronization in a location-aware manner. Since static sensors are sparse, some regions of the shop floor remain unobserved. Integrated Sensing and Communication (ISAC) closes this gap: an ISAC-capable robot shares a single radio front end between wireless communication and radar sensing, so that in each slot it can either exchange data with the BS or sense its surroundings and upload the resulting observation~\cite{du2023overviewresourceallocationintegrated, du2023isacempoweredvehicularnetworksframework}. A robot moving through an unobserved region can thus act as a mobile sensor, reaching areas that the fixed infrastructure cannot. Because sensing and communication share one front end, however, a sensing robot gives up its opportunity to communicate in that slot. Robot sensing therefore joins static sensing and service traffic in competing for a single pool of communication and computation resources, and the question extends from how to split these resources to also when robots should sense rather than communicate.

This joint control is practical in a factory. Unlike vehicular networks, where vehicles belong to different owners, a shop floor can be served by a private 5G network operated by the factory itself, and its AMR fleet is already coordinated by a central fleet manager that assigns tasks and routes~\cite{article}. The same central authority can therefore observe the queues and the freshness of the twin, split the bandwidth and computing resources, and steer which robots sense. In MetaLore-ISAC, a DRL agent at the edge serves as this controller: it jointly allocates the bandwidth and computing resources and sets the sensing thresholds that each robot applies locally.

\subsection{Related Work and Contributions}

DTs are a key enabler of Industry~4.0, supporting the monitoring and control of production systems~\cite{9899718}. In parallel, ISAC has been combined with scheduling and freshness objectives, including sense-or-communicate mode selection for access points~\cite{yan2024communicatesenseapmode} and vehicles~\cite{d4ff4fb29cbb416e844e0a02c780e500,zhang2020deepreinforcementlearningbased}, and age-of-information (AoI) minimization for UAV-based and cell-free ISAC~\cite{bai2025ageinformationminimizationuavenabled,behdad2025cellfreeisacdronedetection}, while cooperation among multiple ISAC nodes has been shown to enlarge sensing coverage and improve localization~\cite{meng2024cooperativeisacnetworksopportunities,han2025networklevelisacdesignstateoftheart}. These works, however, either consider a single sensing node or location, or target sensing performance rather than the freshness of a shared twin, and thus do not address the coverage gaps that arise when a sparse infrastructure must keep a wide area fresh.

Our approach builds on three works in particular. Soleymani et al.~\cite{soleymani2026statusupdatingintegratedsensing} formulate the sense-or-communicate decision under a freshness objective as an MDP, but for a single node without spatial extent. Liu et al.~\cite{liu2023cooperativesensinguploadingqualitycost} maintain a twin from cooperative sensing and uploading by mobile nodes using multi-agent DRL, yet without static infrastructure or a notion of location. Zhan et al.~\cite{zhan2025digitaltwinassistedtaskoffloading} jointly optimize offloading and communication--computation allocation in an ISAC-enabled network to minimize a long-term delay--energy cost under queue stability, but the twin serves only as an input to offloading decisions rather than as a synchronization target whose freshness must be maintained. Together with our prior work MetaLore~\cite{ohri2025metalorelearningorchestratecommunication}, which allocates resources for a fixed sensing infrastructure without explicitly modeling spatial twin freshness, these works leave open the location-aware orchestration of static and mobile sensing for twin freshness, which we address in a smart-factory setting.

The main contributions are as follows:
\begin{itemize}
  \item \emph{Location-aware and multi-objective formulation:} The framework partitions the shop floor into zones and formulates the joint allocation of bandwidth, computation, and robot sensing as a multi-objective problem, balancing twin freshness against end-to-end service delay.
  \item \emph{Spatial freshness metric:} We introduce the Age of Zone Information (AoZI) to quantify the freshness of each region of the twin, exposing zones that no static sensor covers, and redefine Age of Sensor Information (AoSI) ~\cite{ohri2025metalorelearningorchestratecommunication} by location.
  \item \emph{Scalable DRL orchestration:} MetaLore-ISAC leverages DRL to jointly learn the resource splits and two sensing thresholds that each robot applies locally; since the observation and action spaces are independent of the number of robots, the policy remains applicable as robots join or leave the fleet.
  \item \emph{Extended simulation environment:} The MetaLore \cite{ohri2025metalorelearningorchestratecommunication} simulator is extended with ISAC robots that switch between sensing and communication in every slot, and zone-level freshness tracking.
\end{itemize}

The remainder of this paper is organized as follows: Section~II presents the system model, Section~III formulates the orchestration problem and the learning-based solution, Section~IV reports the simulation results, and Section~V concludes.

\section{System Model}
\label{sec:SysModel}

\begin{table}[t]
\centering
\caption{Main notation}
\label{tab:notation}
\footnotesize
\setlength{\tabcolsep}{3pt}
\renewcommand{\arraystretch}{1.1}
\begin{tabular}{@{}p{0.27\columnwidth}p{0.69\columnwidth}@{}}
\toprule
\textbf{Symbol} & \textbf{Description} \\
\midrule
\multicolumn{2}{@{}l}{\emph{Environment and devices}} \\
$Z$ & Shop floor, $[0,W]\times[0,L]$ \\
$d_1, d_2$ & Number of grid cells along each axis \\
$z_{i,j}$, $\mathcal{Z}$ & Zone (grid cell) $(i,j)$; set of the $d_1d_2$ zones \\
$f(x,y)$ & Indices of the zone containing position $(x,y)$ \\
$Z_{\mathrm{c}}, Z_{\mathrm{g}}$ & Covered zones and gap zones \\
$p_k(t)$ & Zone occupied by robot $k$ at slot $t$ \\
$t$, $\tau_{\mathrm{s}}$, $T_e$ & Slot index, slot duration, episode length (slots) \\
$\mathcal{N}, N$ & Set and number of static sensors \\
$\mathcal{K}, K$ & Set and number of ISAC robots \\
$\Delta_n$ & Update interval of sensor $n$ (slots) \\
$\mu_k(t)$ & Mode of robot $k$ (1: sensing, 0: communication) \\
\midrule
\multicolumn{2}{@{}l}{\emph{Jobs, queues, and resources}} \\
$\beta, \psi$ ($\hat{\beta}, \hat{\psi}$) & Data size (Mbits) and computational load (CPU cycles) of a request (or a twin update) \\
$R^{(C)}, R^{(P)}$ & Total communication resource (bandwidth) and MEC processing capacity \\
$\rho^{(C)}, \rho^{(P)}$ & Bandwidth share of the robots; processing share of the service request queue \\
$l(t), \hat{l}(t)$ & Lengths of the service request and twin-update queues (jobs) \\
$q_k(t), \bar{q}(t)$ & Transmission queue of robot $k$; average over robots \\
\midrule
\multicolumn{2}{@{}l}{\emph{Freshness and delay metrics}} \\
$\hat{t}^{(G)}_z(t)$ & Generation time of the latest processed observation of zone $z$ \\
$\mathrm{AoZI}_{z_{i,j}}(t)$ & Age of Zone Information of zone $z_i,_j$ \\
 $\overline{\mathrm{AoZI}}(t)$ & Average AoZI over all zones \\
 $ \mathrm{AoZI}^{\max}(t)$ &  Worst-case AoZI over all zones \\
$t^{(G)}_{k,h}, t^{(E)}_{k,h}$ & Generation and completion time of request $h$ of robot $k$ \\
$\mathrm{AoRI}_{k,h}$ & End-to-end delay of request $h$ of robot $k$ \\
$\mathrm{AoSI}_{k,h}$ & Synchronization delay of request $h$ of robot $k$ \\
\midrule
\multicolumn{2}{@{}l}{\emph{Learning problem}} \\
$\mathbf{o}(t), \mathbf{a}(t)$ & Observation and action of the agent \\
$\mathbf{o}^{(R)}_k(t)$ & Local observation of robot $k$ for applying the threshold rule \\
$\theta_1, \theta_2$ & Age threshold (slots) and buffer threshold (jobs) \\
$\mathcal{H}(t)$ & Set of requests completed at slot $t$ \\
$r(t)$ & Extended MetaLore reward \\
$r^{(S)}, p^{(E)}, p^{(Z)}$ & Synchronization reward, delay penalty, and freshness penalty \\
$c_1, c_2, \eta, w$ & Sync.\ base reward, delay penalty, staleness discount, AoZI weight \\
$D_{\mathrm{th}}$ & Delay threshold (slots) \\
$F(t), D(t)$ & Freshness and latency utilities \\
$A_{\mathrm{ref}}$ & Reference age for normalization ($T_e/2$) \\
$r_\alpha(t), \alpha$ & Weighted reward and freshness weight \\
$\pi, \gamma$ & Policy and discount factor \\
\bottomrule
\end{tabular}
\end{table}

\begin{figure}[t]
    \centering
    \includegraphics[width=\columnwidth]{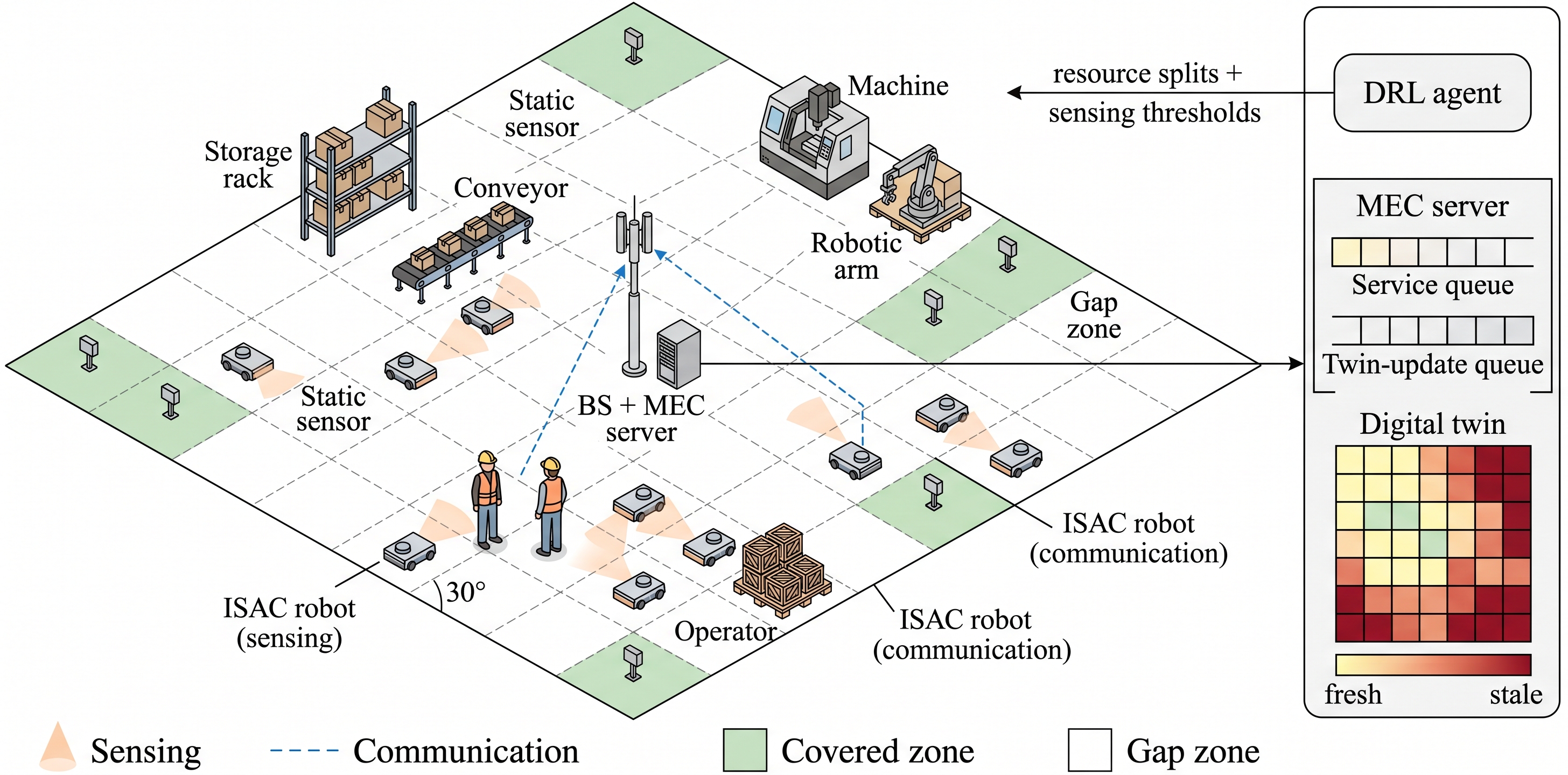}
    \caption{System model: static sensors keep the covered zones fresh, ISAC robots either sense or communicate in each slot, and the DRL agent at the MEC server sets the resource splits and sensing thresholds.}
    \label{fig:scenario}
\end{figure}

We consider a factory shop floor served by a single base station (BS) with a co-located Mobile Edge Computing (MEC) server, as shown in Fig.~\ref{fig:scenario}. The BS maintains a digital twin (DT) of the shop floor that robots query to obtain a fused, up-to-date view of their surroundings, built from the observations of static sensors and robots. Because the twin supports safety-critical decisions, its usefulness depends on its freshness. The BS must therefore sustain two functions that compete for the same bandwidth and computing resources: updating the twin from environmental observations, and serving robots' twin-based queries. The main notation is summarized in Table~\ref{tab:notation}.

\subsection{Environment and System Components}
The shop floor is a $W\times L$ area, and positions on it are continuous coordinates $(x,y)\in[0,W]\times[0,L]$. The floor $Z \subset [0,W]\times[0,L] $ is discretized into a uniform grid of cells, where each cell $z_{i,j}$ is defined by the indices $i \in \{1, …, d_1\}$ and $j\in  \{1, …, d_2\}$, such that $Z=\bigcup z_{i,j}$. We call the cells \emph{zones} and denote by $\mathcal{Z}=\{z_{i,j}\}$ the set of the $d_1d_2$ zones. The function $f:\mathbb{R}^2\rightarrow{} \{1, …, d_1\} \times \{1, …, d_2\}$ maps each position $(x, y) \in \mathbb{R}^2$ to the indices $(i,j)$ of the zone containing it.

Time is divided into slots of equal duration $\tau_{\mathrm{s}}$, and $t\in\mathcal{T}=\{0,1,2,\dots\}$ denotes the slot index; all ages and delays in this paper are measured in slots. Environmental observation is provided by two device classes. A set $\mathcal{N}=\{1,\dots,N\}$ of static sensors is deployed at fixed positions, each permanently monitoring the zone it occupies. A set $\mathcal{K}=\{1,\dots,K\}$ of ISAC-capable robots moves across the shop floor; each robot carries a single radio-frequency (RF) chain that performs either wireless communication or radar sensing, but not both simultaneously.

Two types of jobs flow through the system: \emph{twin updates}, i.e., observations that refresh the twin, and \emph{service requests}, i.e., queries served from the twin. To distinguish them, we place a hat over all symbols related to twin updates, whether generated by a static sensor or by a sensing robot. For every job, the data size is measured in bits and the computational load in CPU cycles, both drawn i.i.d.\ across jobs.

Each sensor $n\in\mathcal{N}$ is fixed at position $(x_{n},y_{n})$ and monitors the zone containing it. Sensor updates are periodic: sensor $n$ generates an update at slot $t$ if and only if $t \bmod \Delta_n = 0$, i.e., $\hat{X}_{n}(t)=\mathbb{1}\{t \bmod \Delta_{n}=0\}$, where $\Delta_{n}$ is its constant update interval.
Each update has data size $\hat{\beta}_{n}(t)\sim\mathrm{Poisson}\big(\hat{\lambda}_{n}^{(C)}\big)$ and computational load $\hat{\psi}_{n}(t)\sim\mathrm{Poisson}\big(\hat{\lambda}_{n}^{(P)}\big)$. The set of sensor-covered zones is $\mathcal{Z}_{\mathrm{c}}=\{z_{i,j} \mid \exists \, n \in \mathcal{N} :f(x_n,y_n)=({i,j}) \}$, and $\mathcal{Z}_{\mathrm{g}}=\mathcal{Z}\setminus \mathcal{Z}_{\mathrm{c}}$ is the set of \emph{gap zones}, which no static sensor observes.

Each robot $k\in\mathcal{K}$ moves according to a random waypoint model. Let us indicate with $p_{k}(t)$ the zone occupied by the robot $k$ at slot $t$. In every slot, the orchestration policy assigns each robot a binary mode $\mu_{k}(t)\in\{0,1\}$, and the robot generates exactly one job accordingly. In sensing mode ($\mu_{k}(t)=1$), robot $k$ produces an observation of its current zone $p_{k}(t)$ with data size $\hat{\beta}_{k}(t)\sim\mathrm{Poisson}(\hat{\lambda}_{k}^{(C)})$ and computational load $\hat{\psi}_{k}(t)\sim\mathrm{Poisson}(\hat{\lambda}_{k}^{(P)})$. In communication mode ($\mu_{k}(t)=0$), it issues a service request for the twin state of its current zone $p_{k}(t)$, with data size $\beta_{k}(t)\sim\mathrm{Poisson}(\lambda_{k}^{(C)})$ and computational load $\psi_{k}(t)\sim\mathrm{Poisson}(\lambda_{k}^{(P)})$.

\subsection{Queueing System}

Following MetaLore~\cite{ohri2025metalorelearningorchestratecommunication}, data flows through two stages regulated by FIFO queues: uplink transmission from the devices to the BS, and processing at the MEC server. Unlike MetaLore, where each device is permanently a sensor or a user, an ISAC robot is assigned per slot whether to sense or communicate, so processing is separated by \emph{job type} rather than by device. A static sensor always generates twin updates, whereas a robot generates a twin update when it senses ($\mu_{k}(t)=1$) and a service request when it communicates ($\mu_{k}(t)=0$).

\emph{Transmission stage.} Each device holds a single FIFO transmission queue that buffers its generated jobs until they are delivered to the BS; for a robot, this queue holds both its observations and its requests. The BS splits its total bandwidth $R^{(C)}$ between the two device classes: a share $\rho^{(C)}(t)$ is assigned to the robots and the remainder $\hat{\rho}^{(C)}(t)=1-\rho^{(C)}(t)$ to the static sensors, with the split chosen by the orchestration policy. 

\emph{Processing stage.} At the BS, delivered jobs are sorted by type into two computation queues: a \emph{service queue} for requests from communication-mode robots, and a \emph{twin-update queue} for observations from both static sensors and sensing-mode robots. Let $l(t)$ and $\hat{l}(t)$ denote the queue lengths, in jobs, at slot $t$. The MEC server splits its processing capacity $R^{(P)}$ (in CPU cycles per second) so that the service queue receives $\rho^{(P)}(t)R^{(P)}\tau_{\mathrm{s}}$ cycles per slot and the twin-update queue $\hat{\rho}^{(P)}(t)R^{(P)}\tau_{\mathrm{s}}$, with $\hat{\rho}^{(P)}(t)=1-\rho^{(P)}(t)$. Each queue is served in FIFO order, and a job departs once its computational load has been processed.

\subsection{Coverage Gaps and Twin Freshness}

Because static sensors are costly to deploy,  $|\mathcal{Z}_{\mathrm{c}}|\le N<d_1d_2$ and the set of gap zones $\mathcal{Z}_{\mathrm{g}}$ is non-empty. Gap zones receive no periodic observation and can be refreshed only by a robot that senses while passing through them. This is where cooperative robot sensing matters: an observation uploaded by one robot refreshes the shared twin, and hence serves every robot that later queries the same zone. Robot sensing can refresh any zone, but it is indispensable in $\mathcal{Z}_{\mathrm{g}}$, which no static sensor can reach.

To measure this freshness, we quantify it per zone. Let $\hat{t}^{(G)}_{z}(t)$ denote the generation time of the most recent observation of zone $z_{i,j}$ processed by slot $t$, from a static sensor or a sensing robot. The twin is initialized at $t=0$, i.e., $\hat{t}^{(G)}_{z_{i,j}}(0)=0$ for all $z_{i,j}\in\mathcal{Z}$. The Age of Zone Information (AoZI) is
\begin{equation}
    \mathrm{AoZI}_{z_{i,j}}(t)=t-\hat{t}^{(G)}_{z_{i,j}}(t).
\label{eqn:Zone_info}
\end{equation}

In a covered zone $z_{i,j}\in\mathcal{Z}_{\mathrm{c}}$, the static sensor generates a new observation every $\Delta_n$ slots, but the zone is refreshed only once this observation has been transmitted and processed at the MEC server. A gap zone $z_{i,j}\in\mathcal{Z}_{\mathrm{g}}$ is refreshed only when a robot senses it, so its age keeps growing until the next robot visit. A large $\mathrm{AoZI}_{z_{i,j}}(t)$ in a gap zone thus marks a stale region that only robot sensing can refresh. 

Per-zone ages describe individual regions, but the orchestration policy must keep the whole twin fresh. We therefore summarize the state of the twin with two map-level metrics. The first is the average AoZI over all zones,
\begin{equation}
    \overline{\mathrm{AoZI}}(t)=\frac{1}{d_1d_2}\sum_{i=1}^{d_1}\sum_{j=1}^{d_2}\mathrm{AoZI}_{z_i,_j}(t),
\label{eqn:mean_aozi}
\end{equation}
which measures the overall staleness of the twin at slot $t$. A low value means that most of the shop floor is represented by recent observations. Being an average, however, it can hide a few badly outdated zones. The second metric is therefore the worst-case AoZI,
\begin{equation}
    \mathrm{AoZI}^{\max}(t)=\max_{z_{i,j}\in\mathcal{Z}}\mathrm{AoZI}_{z_{i,j}}(t),
\label{eqn:max_aozi}
\end{equation}
which gives the age of the stalest zone at slot $t$. Since covered zones are refreshed periodically, this maximum is typically attained in a gap zone that no robot has sensed for a long time, and it indicates how outdated the least-informed part of the twin is.

\subsection{Delay and Synchronization Metrics}

To quantify service quality and twin freshness at request time, we adopt the two metrics of MetaLore~\cite{ohri2025metalorelearningorchestratecommunication}, measured in slots.

\subsubsection{Age of Request Information (AoRI)} is the end-to-end service delay of the $h$-th request of robot $k \in \mathcal{K}$, from generation to completion,
\begin{equation}
    \mathrm{AoRI}_{k,h} = T^{(Q)}_{k,h}+T^{(T)}_{k,h}+T^{(B)}_{k,h}+T^{(P)}_{k,h}, \quad h\in\mathbb{N}_{+},
\label{eqn:E_delay}
\end{equation}
where $T^{(Q)}_{k,h}$ is the time request $h$ spends in the transmission queue of robot $k$, $T^{(T)}_{k,h}$ the transmission time to the BS, $T^{(B)}_{k,h}$ the waiting time in the service queue, and $T^{(P)}_{k,h}$ the processing time at the MEC server. Equivalently, $\mathrm{AoRI}_{k,h}=t^{(E)}_{k,h}-t^{(G)}_{k,h}$, where $t^{(G)}_{k,h}$ and $t^{(E)}_{k,h}$ are the generation and completion times of the request.

\subsubsection{Age of Sensor Information (AoSI)} captures how stale the twin data returned to a request is. Let $p^{\ast}_{k,h}=p_k\big(t^{(G)}_{k,h}\big)$ be the zone occupied by robot $k$ when it issues request $h$. The request is answered with the twin state of $p^{\ast}_{k,h}$ at its completion, whose most recent observation was generated at $\hat{t}^{(G)}_{p^{\ast}_{k,h}}\big(t^{(E)}_{k,h}\big)$. Unlike in MetaLore, this observation is selected by location rather than by device association: it originates from whichever device, static sensor or sensing robot, last refreshed the zone. The AoSI is
\begin{equation}
    \mathrm{AoSI}_{k,h} = \Big|\,t^{(G)}_{k,h} - \hat{t}^{(G)}_{p^{\ast}_{k,h}}\big(t^{(E)}_{k,h}\big)\Big|, \quad k\in\mathcal{K},\ h\in\mathbb{N}_{+}.
\label{eqn:S_delay}
\end{equation}

Together, AoRI and AoSI expose the two competing costs the orchestration policy must balance: service responsiveness and twin freshness at the moment of request.


\section{Problem Formulation}
\label{sec:ProbForm}

\subsection{Markov Decision Process}
We model the joint allocation of communication and computation resources and the control of robot sensing as a Markov Decision Process (MDP), defined by the tuple $\{\mathcal{S}, \mathcal{A}, P(\cdot), r(\cdot), \gamma\}$, where $\mathcal{S}$ is the state space, $\mathcal{A}$ the action space, $P:\mathcal{S}\times\mathcal{A}\times\mathcal{S}\to[0,1]$ the transition probability, $r : \mathcal{S} \times \mathcal{A} \to \mathbb{R}$ the reward, which reflects the synchronization quality and service delay of completed requests as well as the freshness of the whole twin, and $\gamma\in[0,1]$ the discount factor. The transition from one state to the next is determined by the queue dynamics, the mobility of the robots, and the processing of jobs at the MEC server, all driven by the resource splits and sensing decisions taken at each slot. 
Instead of selecting each robot's mode individually, the agent sets two thresholds that every robot applies to its own zone age and queue length, which keeps the action space fixed in size irrespective of the number of robots.

\subsubsection{Observation Space}
At slot $t$, the agent observes a compact summary of the load on the system and the freshness of the twin,
\begin{equation}
    \mathbf{o}(t) = \big[\, l(t),\ \hat{l}(t),\ \overline{\mathrm{AoZI}}(t),\ \bar{q}(t),\ \mathrm{AoZI}^{\max}(t) \,\big] \in \mathbb{R}^{5}_{\ge 0},
\label{eqn:obs}
\end{equation}
where $l(t)$ and $\hat{l}(t)$ are the lengths of the service and twin-update queues at the MEC server, $\overline{\mathrm{AoZI}}(t)$ and $\mathrm{AoZI}^{\max}(t)$ are the average and worst-case zone ages in \eqref{eqn:mean_aozi}--\eqref{eqn:max_aozi}, and $\bar{q}(t)=\frac{1}{K}\sum_{k\in\mathcal{K}}q_{k}(t)$ is the average number of jobs waiting in the robots' transmission queues. The first two entries expose congestion at the MEC server, the fourth congestion on the robots' uplinks, and the remaining two the staleness of the twin.

\subsubsection{Action Space}
Rather than selecting the mode of each robot directly, the agent sets the parameters of a threshold rule that every robot applies locally, together with the two resource splits. The action is
\begin{equation}
    \mathbf{a}(t) = \big[\,  \rho^{(C)}(t),\ \rho^{(P)}(t),\ \theta_{1}(t),\ \theta_{2}(t) \,\big] \in \mathcal{A},
\label{eqn:action}
\end{equation}
where $\rho^{(C)}(t)$ and $\rho^{(P)}(t)$ are the bandwidth and compute resource splits, and $\theta_{1}(t)\ge 0$ and $\theta_{2}(t)\ge 0$ are an age threshold and a buffer threshold. Given these, robot $k$ senses in slot $t$ if and only if its current zone is stale and its own transmission queue is not congested:
\begin{equation}
    \mu_{k}(t) = \mathbb{1}\Big\{\mathrm{AoZI}_{p_{k}(t)}(t) > \theta_{1}(t)\ \wedge\ q_{k}(t) < \theta_{2}(t)\Big\},
\label{eqn:rule}
\end{equation}
where $q_{k}(t)$ is the number of jobs in the transmission queue of robot $k$. The age threshold $\theta_{1}$ controls how stale a zone must become before it is worth sacrificing a request to refresh it, while the buffer threshold $\theta_{2}$ prevents robots with a long backlog from adding observations that would only reach the BS late.

\subsubsection{Robot Observation and Control Signaling}
To apply (8), robot $k$ uses the local decision observation
\begin{equation}
    \mathbf{o}^{(R)}_k(t)=\big[\,p_k(t),\ \mathrm{AoZI}_{p_k(t)}(t),\ q_k(t)\,\big].
\label{eqn:robot_obs}
\end{equation}

Here, \(q_k(t)\) is locally available from the robot transmission buffer, while \(p_k(t)\) (zone/location information) can be obtained from onboard localization or provided by the factory localization system. In contrast, $\mathrm{AoZI}_{p_k(t)}(t)$ is maintained by the DT at the BS, since it depends on the latest processed observation of the zone, which may originate from a static sensor or another robot. The BS therefore provides the robots with the current zone-freshness information together with the control parameters \(\theta_1(t)\) and \(\theta_2(t)\) selected by the orchestration policy. This information can be conveyed through a lightweight control broadcast containing the sensing thresholds and the current AoZI map, from which each robot retrieves the freshness of its current zone. In the considered slotted model, this control information is assumed available at every decision slot before the robots apply (8). In practice, the freshness map and thresholds may be broadcast periodically or upon significant changes, with the signaling period defining the sensing-orchestration timescale.

\subsubsection{Reward}
We consider two reward functions: an extension of the MetaLore~\cite{ohri2025metalorelearningorchestratecommunication} reward and a weighted reward that makes the freshness--delay trade-off explicit.

\emph{Extended MetaLore reward.} MetaLore~\cite{ohri2025metalorelearningorchestratecommunication} rewards each request completed at slot $t$ through two terms: a synchronization reward $r^{(S)}(t)=\sum_{(k,h)\in\mathcal{H}(t)} c_1\,\eta^{\mathrm{AoSI}_{k,h}}$, which grows with the freshness of the data returned to the request, and a delay penalty $p^{(E)}(t)=\sum_{(k,h)\in\mathcal{H}(t)} c_2\,\mathbb{1}\{\mathrm{AoRI}_{k,h}>D_{\mathrm{th}}\}$, which charges each request exceeding the delay threshold $D_{\mathrm{th}}$. Here, $\mathcal{H}(t)$ is the set of requests completed at slot $t$, $c_1>0$, $c_2<0$, and $\eta\in(0,1)$. Since $r^{(S)}$ and $p^{(E)}$ reward freshness only in the zones where requests are issued, we add a third term, a freshness penalty that charges the average zone age at every slot, 
\begin{equation}
    p^{(Z)}(t)=-\,w\,\overline{\mathrm{AoZI}}(t) 
\end{equation}
with $w>0$, so that the entire twin is kept fresh, including zones that are rarely queried. The resulting reward is
\begin{equation}
    r(t) = r^{(S)}(t) + p^{(E)}(t) + p^{(Z)}(t).
\label{eqn:reward}
\end{equation}

\emph{Weighted reward.} As an alternative to~\eqref{eqn:reward}, we define a reward in which the operator sets the balance between freshness and delay explicitly. The reward in~\eqref{eqn:reward} fixes the relative importance of freshness and service delay through the constants $c_1$, $c_2$, and $w$. To let the operator set this balance explicitly, we also define two normalized per-slot utilities. The \emph{freshness utility}
\begin{equation}
    F(t)=\frac{1}{K}\sum_{(k,h)\in\mathcal{H}(t)}\eta^{\mathrm{AoSI}_{k,h}}-\frac{\overline{\mathrm{AoZI}}(t)}{A_{\mathrm{ref}}}
\label{eqn:util_fresh}
\end{equation}
rewards requests served with fresh twin data and penalizes the staleness of the whole twin, while the \emph{latency utility}
\begin{equation}
    D(t)=\frac{1}{K}\sum_{(k,h)\in\mathcal{H}(t)}\eta^{[\mathrm{AoRI}_{k,h}-D_{\mathrm{th}}]^{+}}
\label{eqn:util_delay}
\end{equation}
rewards requests served within the delay threshold. Each per-request term lies in $[0,1]$, the request terms are averaged per robot so that their scale does not grow with $K$, and the zone age is normalized by $A_{\mathrm{ref}}=T_{e}/2$, the episode-average age of a zone that is never refreshed, so that both utilities are of comparable magnitude. The weighted reward is
\begin{equation}
    r_{\alpha}(t)=\alpha\,F(t)+(1-\alpha)\,D(t),\qquad \alpha\in[0,1],
\label{eqn:reward_alpha}
\end{equation}
where $\alpha$ sets the relative importance of twin freshness ($\alpha=1$) and timely service ($\alpha=0$).

\subsection{Problem Formulation}

The objective of the reinforcement learning agent is to learn an optimal policy $\pi : \mathcal{S} \to \mathcal{A}$ that jointly decides sensing thresholds and the communication and computation splits so as to maximize the expected discounted return. Formally the optimization problem is:
\begin{equation}
    \max_{\pi}\ \mathbb{E}_{\pi}\!\left[ \sum_{t=0}^{T}
    \gamma^{t}\, r\big(\mathbf{s}(t), \mathbf{a}(t)\big) \right],
    \quad \text{subject to } \mathbf{a}(t) \in \mathcal{A}.
\label{eqn:problem}
\end{equation}
In a second set of experiments, we solve~\eqref{eqn:problem} with $r(t)$ replaced by the weighted reward $r_{\alpha}(t)$ in~\eqref{eqn:reward_alpha} for different values of $\alpha$, which traces the trade-off between twin freshness and service delay.

The problem is challenging because each decision variable trades one objective against another. Assigning more bandwidth to the robots speeds up their requests and observations, but delays the periodic updates of the static sensors, which keep the covered zones fresh. Assigning more processing capacity to the service queue lowers the AoRI of requests, but slows twin updates and thus raises the AoZI and, in turn, the AoSI of later requests. Lowering the age threshold $\theta_{1}$ makes robots refresh the twin more often, including the gap zones that only they can reach, but each sensing robot gives up a request, and the extra observations load the uplink and the twin-update queue. Raising the buffer threshold $\theta_{2}$ allows congested robots to keep sensing, at the cost of observations that reach the twin late. Since robots move and staleness differs across zones, the best setting changes over time, and the policy must adapt it to the observed congestion and twin freshness.



\section{Simulation Setup and Results}

\begin{figure*}[t]
    \centering
    \includegraphics[width=\textwidth]{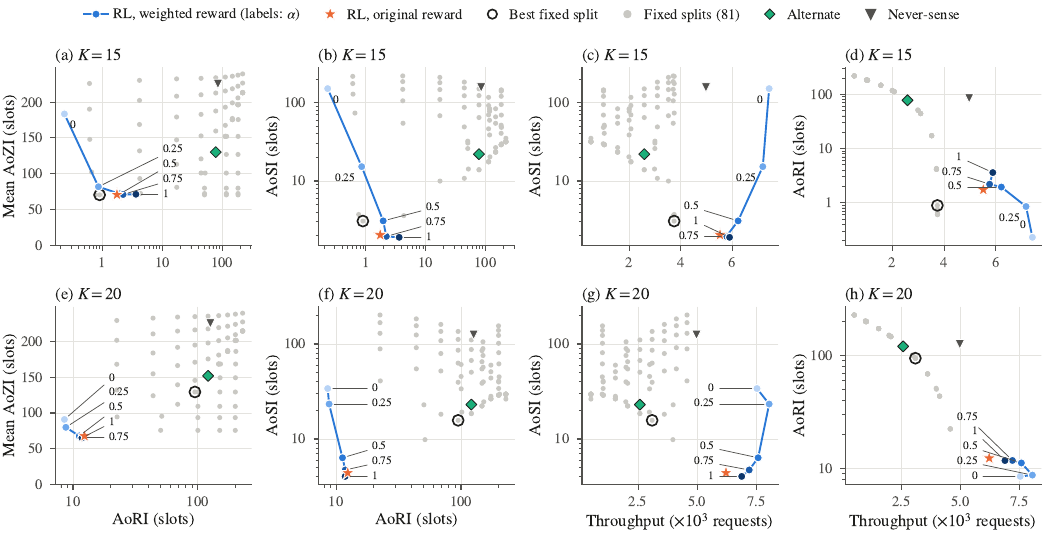}
    \caption{Delay, freshness, and throughput of all policies for $K=15$ (top row) and $K=20$ (bottom row) robots: (a),(e) mean AoZI vs.\ AoRI; (b),(f) AoSI vs.\ AoRI; (c),(g) AoSI vs.\ throughput; (d),(h) AoRI vs.\ throughput. The blue curve shows the policy trained with the weighted reward, with labels giving the freshness weight $\alpha$; grey points are all $81$ fixed resource splits combined with alternate sensing, and the circle marks the best of them. AoRI and AoSI are shown on a logarithmic scale. Lower values of AoRI, AoSI, and AoZI and higher throughput indicate better performance.}
    \label{fig:tradeoff}
\end{figure*}

\subsection{System Parameters and Simulation Configuration}
We simulate a $W\times L = 200\times200$~m shop floor partitioned into a uniform grid of $d_1\times d_2 = 7\times7$, i.e., $49$ zones, served by a single BS with a co-located MEC server at its centre. The grid size balances how precisely the twin represents the floor against how much sensing it requires, so we use a $7\times7$ grid as a compromise. The BS operates with a total bandwidth $R^{(C)}=100$~MHz at a carrier frequency of $1.5$~GHz, with $40$~dBm transmit power and Okumura--Hata path loss, and the MEC server provides a processing capacity of $R^{(P)}=100$~GHz. 

$N=5$ static sensors are placed $20$--$80$~m from the BS and update their zone every slot ($\Delta_n=1$). $K\in\{15,20\}$ ISAC robots move across the floor following a random waypoint model at $1$~m/s. We adopt random waypoint mobility for simplicity, as a standard model that lets robots visit all zones of the floor. Every job, i.e., a sensor update, a robot observation, or a service request, has a Poisson-distributed data size with mean $70$ Mbits and a Poisson-distributed load with mean $5\times10^{9}$ CPU cycles, so that all job types are statistically identical in cost and any difference between policies stems from \emph{when} robots sense and how resources are split. Each episode lasts $T_{e}=500$ slots. The reward constants are $c_1=10$, $\eta=0.8$, $c_2=-2$, $D_{\mathrm{th}}=2$ slots, and $w=0.1$. The parameters are chosen such that the offered load approaches the uplink and MEC capacity at $K=15$ and exceeds it at $K=20$, which allows us to evaluate the policies both below and near the capacity limit.

The agent is trained with PPO~\cite{schulman2017ppo}, using the Stable-Baselines3 implementation~\cite{stable-baselines3} with its default hyperparameters. For each $K$, we train $5$ independent runs with different seeds and evaluate every run on $100$ episodes.

\subsection{Compared Policies}
We compare the following policies:
\begin{itemize}
    \item \textbf{Never-sense:} robots always communicate, the twin is refreshed by the static sensors only.
    \item \textbf{Alternate:} all robots sense in even slots and communicate in odd slots, with equal splits $\rho^{(C)}=\rho^{(P)}=0.5$.
    \item \textbf{Best fixed split:} Alternate sensing combined with the best of all $81$ static splits $(\rho^{(C)},\rho^{(P)})\in\{0.1,\dots,0.9\}^2$, selected by exhaustive search for each $K$.
    \item \textbf{RL, original reward:} the learned policy which sets $\theta_1$, $\theta_2$, $\rho^{(C)}$, and $\rho^{(P)}$ at every slot and is trained with the reward in~\eqref{eqn:reward}.
    \item \textbf{RL, weighted reward:} the same policy and action space, trained with the weighted reward $r_{\alpha}$ in~\eqref{eqn:reward_alpha}, which weighs freshness against delay through a single parameter $\alpha\in[0,1]$. We train one policy for each $\alpha\in\{0,0.25,0.5,0.75,1\}$ with $3$ runs each.
\end{itemize}

\begin{table}[t]
\centering
\caption{Performance of the learned policy and the fixed rules (mean over 100 evaluation episodes; RL: mean $\pm$ std over 5 training seeds). Ages and delay in slots, throughput in served requests per episode.}
\label{tab:main}
\footnotesize
\setlength{\tabcolsep}{3pt}
\begin{tabular}{llrrrr}
\toprule
$K$ & Policy & AoRI & AoSI & AoZI & Thr. \\
\midrule
15 & RL (original reward) & 1.7 $\pm$ 0.2 & \textbf{2.0 $\pm$ 0.1} & 70.8 $\pm$ 0.2 & \textbf{5,520 $\pm$ 85} \\
 & Best fixed split & \textbf{0.9} & 3.1 & \textbf{70.5} & 3,739 \\
 & Alternate & 77.8 & 22.0 & 130.1 & 2,580 \\
 & Never-sense & 84.6 & 156.9 & 225.2 & 4,974 \\
\midrule
20 & RL (original reward) & \textbf{12.4 $\pm$ 1.5} & \textbf{4.4 $\pm$ 0.6} & \textbf{67.7 $\pm$ 2.5} & \textbf{6,220 $\pm$ 795} \\
 & Best fixed split & 94.9 & 15.7 & 129.4 & 3,096 \\
 & Alternate & 121.0 & 23.0 & 152.0 & 2,579 \\
 & Never-sense & 126.3 & 124.7 & 225.2 & 4,974 \\
\bottomrule
\end{tabular}
\end{table}

\subsection{Comparison with Fixed Policies}

\begin{figure}[t]
    \centering
    \includegraphics[width=\columnwidth]{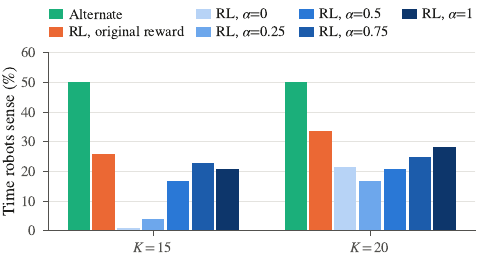}
    \caption{Fraction of time slots in which robots sense, averaged over training runs, for $K=15$ and $K=20$ robots. Alternate senses in half of the slots.}
    \label{fig:sensing}
\end{figure}

Table~\ref{tab:main} summarizes the results for the policy trained with the original reward and Fig.~\ref{fig:tradeoff} places it, marked by the star, among all fixed policies. The learned policy outperforms all fixed policies at every load. No fixed configuration, including all $81$ static splits, achieves lower AoRI, lower AoSI, and higher throughput simultaneously. The nature of this gain changes with the load.

At $K=15$, the system has enough capacity, so any reasonable split keeps the queues short and the best fixed split already attains low delay and staleness. The learned policy matches its freshness  while serving $48\%$ more requests. The gain comes from when robots sense: Fig.~\ref{fig:sensing} shows that alternate devotes half of all slots to sensing, whereas the learned policy senses in only $26\%$ of them, mostly when a robot's zone is stale. The learned policy therefore issues more requests than alternate, so its gains result from using the available slots for communication when sensing is not needed.

\begin{figure}[t]
    \centering
    \includegraphics[width=\columnwidth]{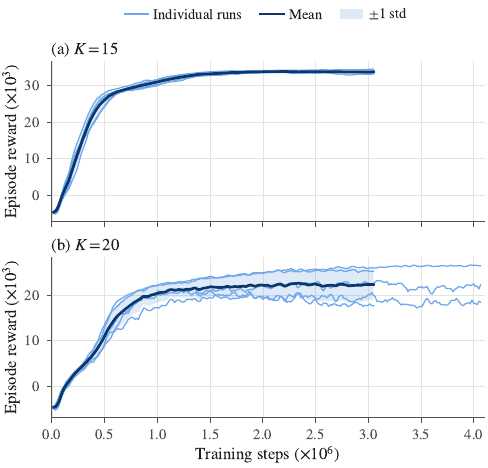}
    \caption{Training convergence of the proposed policy for (a) $K=15$ and (b) $K=20$ robots. Thin lines show the five independent training runs, the bold line their mean, and the shaded area $\pm1$ standard deviation; the mean is shown up to the length of the shortest run.}
    \label{fig:convergence}
\end{figure}

At $K=20$, the system operates near its capacity and the fixed policies break down. Because they keep sensing on a fixed schedule regardless of congestion, their queues build up: the best fixed split reaches an AoRI of $94.9$ slots and a twin age of $129$ slots. The learned policy instead adapts its sensing to the queue state and senses in only $34\%$ of the slots, reducing the AoRI by a factor of $7.7$, the AoSI by $3.6$, and the AoZI by $1.9$, while doubling the throughput.

Fig.~\ref{fig:convergence} shows the convergence of the trainings. At $K=15$, all runs converge within about $1.5\times10^{6}$ steps with nearly identical rewards ($34{,}090\pm260$). At $K=20$, the runs converge to two distinct levels, which explains the larger spread in Table~\ref{tab:main}.

\subsection{Freshness--Delay Trade-off}
Fig.~\ref{fig:tradeoff} and Fig.~\ref{fig:sensing} show the policies obtained with the weighted reward~\eqref{eqn:reward_alpha} for different values of $\alpha$. For $\alpha=0$, the agent ignores freshness and almost stops sensing ($1\%$ of slots at $K=15$). The delay drops to $0.2$ slots, but the twin becomes stale (AoSI of $152$ slots). As $\alpha$ grows, the agent lowers the age threshold $\theta_1$ and allocates more MEC capacity to twin updates, trading delay for freshness. Most of the freshness gain is obtained by $\alpha\approx0.5$. At $K=15$, increasing $\alpha$ from $0$ to $0.5$ reduces the AoSI from $152$ to $3.1$ slots at the cost of less than $2$ slots of delay, whereas increasing it further to $1$ improves the AoSI only to $1.9$ slots while nearly doubling the delay. The mean AoZI saturates at about $65$--$72$ slots for $\alpha\geq0.25$, since robots move randomly and some zones are visited rarely. The policy only controls when robots sense, not where they go. At $K=20$, the curve is compressed, as the AoRI cannot drop below about $8$ slots even for $\alpha=0$. The policy trained with the original reward lies on this curve near $\alpha\in[0.75,1]$, and no fixed policy is better than any point of the curve in all metrics simultaneously. The weight $\alpha$ thus lets the operator select the operating point along freshness--delay trade-off without sacrificing the advantage over fixed configurations.


\section{Conclusion}

We presented MetaLore-ISAC, a location-aware framework that jointly orchestrates communication, computation, and robot sensing to keep a factory shop-floor digital twin fresh. By partitioning the floor into zones and tracking their freshness with the Age of Zone Information, the framework exposes regions that no static sensor covers and lets ISAC robots act as mobile sensors for them. A DRL agent learns the resource splits together with two thresholds that each robot applies locally to decide whether to sense or communicate.

Simulations show that the learned policy outperforms all fixed policies, including an exhaustive search over static resource splits, at every load. Below capacity, it attains the same freshness while serving $48\%$ more requests, by sensing only when a robot's zone is stale. Near capacity, where fixed rules break down, it reduces the service delay by a factor of $7.7$ and the staleness of served data by a factor of $3.6$, while doubling the throughput. A weighted reward lets the operator trade twin freshness against service delay through a single parameter. 

Our results also reveal the limits of this approach. As the load exceeds the uplink capacity, all policies degrade, and since the policy controls when robots sense but not where they move, rarely visited zones bound the achievable twin freshness. Future work may therefore integrate task-driven robot mobility and path planning into the orchestration, so that robots can be steered towards stale zones that their production tasks rarely cover, and adapt the sensing rate of static sensors to the available capacity.

\section*{Acknowledgment}
The system-model illustration in Fig.~\ref{fig:scenario} was generated with Google Gemini from a text description written by the authors.

This work was financed in part by the  CAPES-COFECUB cooperation program (CAPES project numbers: 88887.987121/2024-00 and 88881.987122/2024-01, COFECUB project number: Ma1074/25).


\bibliographystyle{IEEEtran}
\bibliography{references}

\end{document}